\documentclass[preprint,11pt,a4paper]{elsarticle}

  \usepackage[T1]{fontenc}
\usepackage[margin=25mm]{geometry}
\usepackage{amsmath,amssymb,amsthm,mathtools,mathrsfs}
\usepackage{booktabs,array,etoolbox}
\usepackage[unicode,colorlinks=true,allcolors=blue!45!black]{hyperref}
\numberwithin{equation}{section}
\newtheorem{theorem}{Theorem}[section]
\newtheorem{proposition}[theorem]{Proposition}

\newtheorem{corollary}[theorem]{Corollary}
\theoremstyle{remark}
\newtheorem{remark}{Remark}[section]

\newcommand{\dd}{\mathrm d}

\DeclareMathOperator{\dn}{dn}
\newcommand{\HG}[4]{{}_2F_1\!\left(#1,#2;#3;#4\right)}
\allowdisplaybreaks[2]
\journal{Physica D: Nonlinear Phenomena}
\hypersetup{pdftitle={Integration of a two-component system for dispersive shock waves in the Korteweg--de Vries equation},pdfauthor={R.N. Garifullin}}
\begin{document}
\begin{frontmatter}
\title{Integration of a two-component system for dispersive shock waves in the Korteweg--de Vries equation}
\author[ufa]{R.N.~Garifullin}
\ead{rustem@matem.anrb.ru}
\address[ufa]{Institute of Mathematics, Ufa Federal Research Centre, Russian Academy of Sciences, Ufa, Russia}
\begin{abstract}
We study a two-component system of ordinary differential equations for
the slowly varying parameters of an elliptic wave profile. The system
arises in the asymptotic description of dispersive shock waves in the
Korteweg--de Vries equation. We use the roots of the cubic polynomial
that defines the profile and an Abelian integral of the second kind to
reduce the system to a linear hypergeometric equation. We construct
the general local solution with two essential constants and find two
functionally independent first integrals. We also study invariant
surfaces and degenerate solution curves. On one of these surfaces,
the system reduces to a scalar equation that is locally equivalent
to the Kudashev equation by an explicit algebraic change of variables.
\end{abstract}
\end{frontmatter}

\section{Introduction}\label{sec:intro}

In the Korteweg--de Vries (KdV) equation, a dispersive shock wave
forms a region of rapid oscillations with slowly varying parameters.
Gurevich and Pitaevskii used Whitham modulation theory to describe
this region~\cite{GP1971,GP1974}. Kamchatnov reviews the theory of
dispersive shock waves and its development~\cite{Kamchatnov2021}.

The formal asymptotics of common solutions of the KdV equation and
stationary equations associated with its nonautonomous symmetries
lead to ordinary differential equations for the slowly varying
parameters of the leading elliptic profile. We integrate the following
two-component system derived in~\cite{Garifullin2012,Garifullin2016}
\begin{equation}\label{g:system}
 \begin{aligned}
 \alpha_\sigma&=\frac{\alpha(K-L)}{2(\alpha-\sigma)L},\\
 \beta_\sigma&=-\frac{\beta(3L+2K)}{2(\alpha-\sigma)L},\\[3pt]
 L&=\beta-\alpha[6(\alpha+1)(\alpha+2)+\sigma],\\
 K&=10\alpha^2+24\alpha+\sigma+12.
 \end{aligned}
\end{equation}
Here $\alpha=\alpha(\sigma)$ and $\beta=\beta(\sigma)$. We work in
the region $(\alpha-\sigma)L\ne0$.
The general local solution depends on two essential constants. We
give an explicit change of variables that reduces the system to a
linear hypergeometric equation. This yields a general parametric
solution and two functionally independent first integrals, establishing the local
hypergeometric integrability conjectured for the scaling reductions
in~\cite[Eqs.~(3.1)--(3.2)]{SS}. The first integrals use Gauss and
Appell hypergeometric functions with locally fixed branches.
The variables $a,b,s$ used in~\cite{Garifullin2016} are related to
$\alpha,\beta,\sigma$ by
\[
 \alpha=6a-3,\qquad
 \beta=24(-18a^3+9a^2-3as+b),\qquad
 \sigma=12s-3.
\]

For comparison, we consider the Kudashev equation
\begin{equation}
 \frac{\dd R}{\dd z}=
 \frac{486R^4-171R^2+9zR+5}
 {9(54R^3-9R+z)(2R+3z)}.
 \label{eq:K}
\end{equation}
A first integral in terms of hypergeometric functions was found
in~\cite{SS}. Opanasenko and Ferapontov~\cite{OF} and Demina and
Nechitailo~\cite{DN} later developed other methods of integration.
Section~\ref{sec:Korigin} reviews the origin of the equation and these
methods. It also gives a compact coordinate formula for
the reduction to a Riccati equation.

We use the following normalization of the KdV equation
\begin{equation}\label{KDV}
 u_t+uu_x+u_{xxx}=0
\end{equation}

The Kudashev equation arises when constructing a common formal
solution of the KdV equation and the constraint
\begin{equation}
 u_{xxxx}+\frac53uu_{xx}+\frac56u_x^2
       +\frac5{18}(u^3-tu+x)=0.
 \label{eq:KdVGsl}
\end{equation}
This constraint is obtained by integrating the stationary condition
for a linear combination of the higher symmetry
\begin{equation}\label{komKdV}
 u_{\tau_1}=\partial_x\left(u_{xxxx}+\frac53uu_{xx}
       +\frac56u_x^2+\frac5{18}u^3\right)
\end{equation}
and the Galilean symmetry $u_{\tau_2}=1-tu_x$.
A particular solution of the Kudashev equation is related to
Potemin's self-similar modulation~\cite{Potemin1988} in the
oscillatory region of the special Gurevich--Pitaevskii solution.
This special solution was shown to satisfy \eqref{eq:KdVGsl}
in~\cite{Suleimanov1993,Suleimanov1994}. The derivation of the slow
equation and the phase shift were studied
in~\cite{GarifullinSuleimanovTarkhanov2010}.

System~\eqref{g:system} comes from a different nonautonomous
symmetry of the KdV equation that involves scaling.
The corresponding stationary condition is
\begin{equation}
 \partial_x\!\left(u_{xxxx}+\frac53uu_{xx}
        +\frac56u_x^2+\frac5{18}u^3\right)
 \mp\frac{2u+xu_x-3t(u_{xxx}+uu_x)}6=0,
 \label{gpm:constraint}
\end{equation}
Here $2u+xu_x-3t(u_{xxx}+uu_x)$ is the characteristic of the scaling
symmetry. The common solutions relevant to the physical problem and
their Whitham asymptotics were studied
in~\cite{GarifullinSuleimanov2010} in connection with the transition
from weak discontinuities to dispersive shock waves.

Section~\ref{sec:garifullin} recalls how the formal expansion leads
to the two-component system. It also presents the linearization,
the general local solution, and the first integrals.
Section~\ref{sec:surfaces} studies invariant surfaces and degenerate
solution curves. It also gives an explicit local algebraic
correspondence between the scalar reduction on $\beta=0$ and the
Kudashev equation.

\section{The Kudashev equation and its integration}
\label{sec:Korigin}

\subsection{The original asymptotic problem}

We recall how the Kudashev ODE arises from a common formal
solution of the KdV equation \eqref{KDV} and the constraint
\eqref{eq:KdVGsl}. Using the normalizations
of~\cite{OF,GarifullinSuleimanovTarkhanov2010}, we set
\begin{equation}
 \begin{gathered}
 z=xt^{-3/2},\qquad \phi=t^{7/4}f(z)+f_1(z),\\
 u=\sqrt t\,[v_0(\phi,z)+t^{-7/4}v_1(\phi,z)+\cdots],\qquad
 g=f'(z),\quad R=\frac{7f}{4g}-\frac32z.
 \end{gathered}\label{eq:Kansatz}
\end{equation}
Substituting this ansatz into \eqref{KDV} and \eqref{eq:KdVGsl}
gives the following leading-order equations, respectively.
\begin{align*}
 g^2v_{0,\phi\phi\phi}+(v_0+R)v_{0,\phi}&=0,\\
 g^4v_{0,\phi\phi\phi\phi}
 +\frac56g^2(2v_0v_{0,\phi\phi}+v_{0,\phi}^2)
 +\frac5{18}(z-v_0+v_0^3)&=0.
\end{align*}
Eliminating the higher derivatives in turn gives a first-order
equation in the fast variable $\phi$.
\begin{equation}
 g^2v_{0,\phi}^2+\frac13v_0^3+Rv_0^2
 +\left(6R^2-\frac53\right)v_0
 +5R-18R^3-\frac53z=0.
 \label{eq:Kcubic}
\end{equation}
At the next order, the compatibility condition for the equations
for the first correction gives the Kudashev equation \eqref{eq:K}
for $R$.

\subsection{Known methods of integration}

The first integral in~\cite{SS} shows that \eqref{eq:K} can be
integrated locally in terms of hypergeometric functions.
The method in~\cite{OF} uses a reduction of third-order differential
equations with $\mathrm{SL}(2,\mathbb R)$ symmetry. In particular,
solutions of the linear equation
\begin{equation}
 \theta(1-\theta)F''+
 \left(\frac12-\frac56\theta\right)F'
 +\frac{35}{144}F=0.
 \label{eq:OFgauss}
\end{equation}
give a parametrization of the general solution of \eqref{eq:K}.
With $T=144\theta(\theta-1)(F')^2+5F^2$, the formulas are
\begin{equation}
 \begin{aligned}
 R&=\frac{\varsigma\sqrt{15}\,F}{3\sqrt T},\\
 z&=-\frac{8\varsigma\sqrt{15}}{3T^{3/2}}
 \left(144\theta^2(\theta-1)(F')^3
 -72\theta(\theta-1)F(F')^2+\frac5{12}F^3\right),
 \end{aligned}\label{eq:OFparam}
\end{equation}
where $\varsigma=\pm1$ and the square root is chosen locally.
A common factor in $F$ cancels, leaving one essential constant.

Demina and Nechitailo~\cite{DN} use two independent non-polynomial
invariants that satisfy a linear second-order equation in one of
the variables. The same idea has a simple form for a Riccati
equation. If
\[
 \eta'=-\eta^2-p\eta-q,\qquad F_i''+pF_i'+qF_i=0,
\]
then both functions $J_i=F_i'-\eta F_i$ satisfy
$J_i'=-(p+\eta)J_i$. Hence the ratio $J_1/J_2$ is constant.
This identity explains how a common cofactor gives a first integral.

\subsection{Direct reduction to a Riccati equation}
\label{sec:shortK}

The Kudashev equation belongs to the class of Abel equations
reducible to Riccati equations~\cite[Sections~3--4]{OF}.
The following coordinate formula is convenient for comparing
the reductions used here.

\begin{proposition}\label{prop:compactK}
Let $y=y(\theta)$ satisfy the ODE
\begin{equation}
 y'=\frac{5}{12(1-\theta)}y^2
     +\frac{2-\theta}{6\theta(1-\theta)}y
     -\frac{7}{12(1-\theta)}.
 \label{eq:shortRiccati}
\end{equation}
The change of variables
\begin{equation}
 \begin{aligned}
 R&=\frac{\varsigma}{\sqrt{15y^2+3}},\\
 z&=4R-14R^3-\frac{10}{3}R(3R^2-1)
                      \left(\frac2\theta-1\right)y
 \end{aligned}\label{eq:shortmap}
\end{equation}
parametrizes every local solution of \eqref{eq:K} through a point
in the regular image of the map. Here we restrict to points where
both ODEs and the map are defined, the Jacobian determinant is
nonzero, and $\dd z/\dd\theta\ne0$ along the Riccati solution.
The sign $\varsigma=\pm1$ selects the branch.
\end{proposition}
\begin{proof}
We have $R'=-15yR^3y'$. We clear the denominators in \eqref{eq:K}
and substitute this derivative, using $R^2=(15y^2+3)^{-1}$.
This gives the Riccati equation \eqref{eq:shortRiccati}. We also have
\begin{equation}
 \frac{\partial(R,z)}{\partial(\theta,y)}
 =\frac{100y^2R^4(3R^2-1)}{\theta^2}.
 \label{eq:shortjac}
\end{equation}
The nonzero Jacobian determinant gives the local inverse.
\end{proof}
The substitution
 \begin{gather*}y=1-\frac{12(1-\theta)}5\frac{H'}H\end{gather*}
expresses the solutions of \eqref{eq:shortRiccati} in terms of
solutions of the linear hypergeometric equation
\begin{equation}
 \theta(1-\theta)H''-\frac{1+5\theta}{3}H'
                   +\frac5{36}H=0.
 \label{eq:shortGauss}
\end{equation}

Indeed, the standard substitution $y=-12(1-\theta)Y'/(5Y)$
expresses the Riccati solutions in terms of solutions of
\[
 Y''-\frac{2+5\theta}{6\theta(1-\theta)}Y'
       -\frac{35}{144(1-\theta)^2}Y=0,
\]
The substitution $Y=(1-\theta)^{5/12}H$ gives
\eqref{eq:shortGauss}. A basis of solutions and the general solution
are given by
\begin{equation}
 \begin{aligned}
 H_1&=\HG{-\tfrac16}{\tfrac56}{-\tfrac13}{\theta},\\
 H_2&=\theta^{4/3}
       \HG{\tfrac76}{\tfrac{13}6}{\tfrac73}{\theta},\qquad
 H=C_1H_1+C_2H_2.
 \end{aligned}\label{eq:shortbasis}
\end{equation}
Only the ratio $C_2/C_1$ is essential. For example, a first integral
in the variables $(\theta,y)$ is
\begin{equation}
 \frac{12(1-\theta)H_1'+5(y-1)H_1}
      {12(1-\theta)H_2'+5(y-1)H_2}=C.
 \label{eq:shortintegral}
\end{equation}
Formula \eqref{eq:shortmap} determines whether $(R,z)$ is real.
The auxiliary variables may be complex.

\subsection{The periodic profile and Potemin's particular solution}
\label{sec:Kperiodic}

So far, we have allowed general profiles in the fast variable.
To explain the role of Potemin's solution of the Whitham equations,
let $\rho_1<\rho_2<\rho_3$ be the simple real roots of the cubic
polynomial in \eqref{eq:Kcubic} obtained by dropping the derivative
term. Recall that $g=f'(z)$ by \eqref{eq:Kansatz}. We choose the
phase orientation so that $g>0$ and set the phase origin at the
profile maximum for each fixed $z$. On the oscillation interval
$\rho_2\le v_0\le\rho_3$, we then have
\begin{equation}
 \begin{gathered}
 v_0=\rho_1+(\rho_3-\rho_1)
 \dn^2\!\left(
 \frac{\sqrt{\rho_3-\rho_1}}{\sqrt{12}\,g}
 \phi;k\right),\qquad
 k^2=\frac{\rho_3-\rho_2}{\rho_3-\rho_1}.
 \end{gathered}\label{eq:Kperiodprofile}
\end{equation}
Here $\dn(x;k)$ is the Jacobi elliptic function and $K(k)$ is the
complete elliptic integral of the first kind with modulus $k$.
The period of $\dn^2(x;k)$ in $x$ is $2K(k)$. Setting the period
in $\phi$ to $2\pi$ therefore gives
\[
 g=\frac{\pi\sqrt{\rho_3-\rho_1}}{\sqrt{12}\,K(k)}.
\]
This gives an additional condition on the solution of \eqref{eq:K}.

For the real branch that satisfies the Gurevich--Pitaevskii matching
conditions with the roots of the cubic equation $u^3-tu+x=0$, the
fixed period selects the modulation described by Potemin's
solution~\cite{SS,OF,GarifullinSuleimanovTarkhanov2010, Potemin1988}.
The leading cnoidal profile \eqref{eq:Kperiodprofile} is periodic
in the fast variable, with parameters that vary slowly with $z$.
Potemin's branch is one member of the general one-parameter family
of solutions of \eqref{eq:K}.

\section{A two-component system from a scaling symmetry of KdV}
\label{sec:garifullin}

\subsection{The leading term of the formal solution}

Consider common formal solutions of the KdV equation \eqref{KDV}
and the stationary equation with the plus sign in \eqref{gpm:constraint}.
\begin{equation}
 \partial_x\!\left(u_{xxxx}+\frac53uu_{xx}
        +\frac56u_x^2+\frac5{18}u^3\right)
 +\frac{2u+xu_x-3t(u_{xxx}+uu_x)}6=0.
 \label{g:constraint}
\end{equation}

Following~\cite{Garifullin2016}, we write the leading term of
the formal solution and the phase as follows.
\begin{equation}
 \begin{gathered}
 u(t,x)\sim tU_0(\phi,s),\qquad s=xt^{-2},\\
 \phi=t^{5/2}\mathfrak f(s)+n(s),\qquad
 a=2s-\frac{5\mathfrak f}{2\mathfrak f_s},\\
 \mathfrak f_s^2U_{0,\phi}^2+\mathcal P(U_0)=0,\qquad
 \mathcal P(X)=\frac{X^3}{3}-aX^2+(6a^2-3a+s)X-b.
 \end{gathered}\label{g:ansatz}
\end{equation}
At the next order, the compatibility condition for the first correction
gives the system~\cite{Garifullin2016}
\begin{equation}\label{g:original}
 \begin{aligned}
 a_s&=\frac{(2a-1)\mathcal M}{(a-2s)\mathcal L},\\
 b_s&=\left(36a-3s-54a^2-\frac92\right)a_s
 -\frac{108a^3-108a^2+6as+6b+27a-4s}{2(a-2s)},\\
 \mathcal M&=288a^3-192a^2+24as+27a-4s-4b,\\
 \mathcal L&=-576a^3+504a^2-126a-48as+8b+12s+9.
 \end{aligned}
\end{equation}
Under the change of variables
\[
 \alpha=6a-3,\qquad
 \beta=24(-18a^3+9a^2-3as+b),\qquad
 \sigma=12s-3
\]
system \eqref{g:original} takes the form \eqref{g:system}.

With these variables, the formula for $a$ in \eqref{g:ansatz}
gives an equation for the phase function $\mathfrak f$.
\[
 \mathfrak f_\sigma=\frac{5\mathfrak f}{4(\sigma-\alpha)}.
\]
We add this equation to \eqref{g:system}. Along real solutions of
the extended system with $\alpha\beta\mathfrak f\ne0$, the
logarithmic derivatives are equal.
\[
 \frac{\dd}{\dd\sigma}\log|\alpha^2\beta|
 =\frac{\dd}{\dd\sigma}\log(\mathfrak f^2)
 =\frac{5}{2(\sigma-\alpha)}.
\]
Thus, for $\mathfrak f\ne0$, the ratio
$\alpha^2\beta/\mathfrak f^2$ is a first integral of the extended
system, so
\[
 \alpha^2\beta=\kappa\mathfrak f^2,\qquad \kappa=\mathrm{const}.
\]

In the slow variables $(A,B,s)$ of~\cite{SS}, the plus-sign
system is Eq.~(3.2), which is \eqref{g:original} with $(A,B)=(a,b)$.
The opposite-sign system is Eq.~(3.1). In these conventions, if
$(A_+(s),B_+(s))$ solves Eq.~(3.2), then
$(A_+(-s),B_+(-s))$ solves Eq.~(3.1). This follows by substituting
$-s$ on the right-hand sides and reversing the signs of the
derivatives. The integration results therefore apply to both
systems. Reality and periodicity are conditions on the physical
profile for each sign.

\subsection{A change of variables based on the roots of the cubic polynomial}

In the cubic polynomial in \eqref{g:ansatz}, set
$X=(\alpha+3-\rho)/2$ and express the coefficients in terms of
$\alpha,\beta,\sigma$. This gives the new polynomial
\begin{equation}
 P(\rho)=-24\mathcal P\left(\frac{\alpha+3-\rho}{2}\right)
 =\rho^3-2(\alpha+3)\rho^2+[3(\alpha+2)^2+\sigma]\rho+\beta.
 \label{g:cubic}
\end{equation}
The coefficients in \eqref{g:system} are related to this polynomial
by $L=P(-\alpha)$ and $K=P'(-\alpha)$, where the derivative is with
respect to $\rho$.

We now consider the generic case. Let $\rho_1,\rho_2,\rho_3$ be
distinct roots of $P$, with a fixed local labeling. For $\alpha\ne0$,
we pass from $(\alpha,\beta,\sigma)$ to $(v,w,m)$ by setting
\begin{equation}
 v=-\frac{\rho_1}{\rho_3-\rho_1},\qquad
 w=-\frac{\rho_3-\rho_1}{2\alpha},\qquad
 m=\frac{\rho_2-\rho_1}{\rho_3-\rho_1}.
 \label{g:roots}
\end{equation}
Using \eqref{g:roots} and $2(\alpha+3)=\rho_1+\rho_2+\rho_3$, we recover
the roots as
\begin{equation}
 (\rho_1,\rho_2,\rho_3)
 =\frac{6w}{1+(m+1-3v)w}(-v,m-v,1-v).
 \label{g:inverseroots}
\end{equation}
Vieta's formulas for \eqref{g:cubic} give the original variables
\begin{equation}
 \begin{aligned}
 \alpha&=\frac{\rho_1+\rho_2+\rho_3}{2}-3,\qquad
 \beta=-\rho_1\rho_2\rho_3,\quad
 \sigma=\rho_1\rho_2+\rho_1\rho_3+\rho_2\rho_3-3(\alpha+2)^2.
 \end{aligned}\label{g:inverse}
\end{equation}
Formulas \eqref{g:inverseroots} and \eqref{g:inverse} give the explicit
inverse change of variables. Its Jacobian determinant is
\begin{equation}
 \frac{\partial(\alpha,\beta,\sigma)}{\partial(v,w,m)}
 =\frac{23328m(m-1)w^5}{[1+(m+1-3v)w]^7}.
 \label{g:jac}
\end{equation}
From now on, primes denote derivatives with respect to $m$ in this section.

\begin{proposition}\label{g:rootprop}
Suppose that $(\alpha-\sigma)L\ne0$ and that \eqref{g:roots} is
defined and locally invertible. With $m$ as the independent
variable, system \eqref{g:system} takes the form
\begin{align}
 m(m-1)v'&=v(v-1)[1+2(v-m)w],\label{g:rootv}\\
 m(m-1)w'&=[3v^2-2(m+1)v+m]w^2
                 +(4v-2m-1)w+\frac54.
 \label{g:rootomega}
\end{align}
\end{proposition}
\begin{proof}
Differentiating $P(\rho_i(\sigma))=0$ along a solution of
\eqref{g:system} gives
\[
 (\rho_i)_\sigma=
 \frac{
  2\alpha_\sigma\rho_i^2
  -[1+6(\alpha+2)\alpha_\sigma]\rho_i
  -\beta_\sigma
 }{
  \displaystyle\prod_{j\ne i}(\rho_i-\rho_j)
 },
 \qquad i=1,2,3,
\]
where $\alpha_\sigma$ and $\beta_\sigma$ come from \eqref{g:system}.

Differentiating \eqref{g:roots} gives
\[
 \begin{aligned}
  m_\sigma&=\frac{(\rho_2)_\sigma+(m-1)(\rho_1)_\sigma-m(\rho_3)_\sigma}{\rho_3-\rho_1},\\
  v_\sigma&=\frac{(v-1)(\rho_1)_\sigma-v(\rho_3)_\sigma}{\rho_3-\rho_1},\\
  w_\sigma&=-\frac{(\rho_3)_\sigma-(\rho_1)_\sigma+2w\alpha_\sigma}{2\alpha}.
 \end{aligned}
\]

Substituting the expressions for $(\rho_i)_\sigma$ and using
\eqref{g:inverseroots} and \eqref{g:inverse}, we obtain
\begin{equation}\label{g:rootflow}
 \begin{aligned}
  m_\sigma&=\Lambda\,m(m-1),\\
  v_\sigma&=\Lambda\,v(v-1)[1+2(v-m)w],\\
  w_\sigma&=\Lambda\left[
   (3v^2-2(m+1)v+m)w^2+(4v-2m-1)w+\frac54
  \right],
 \end{aligned}
\end{equation}
where $\Lambda=2\alpha^2w/[(\sigma-\alpha)L]$.
The assumptions give $(\alpha-\sigma)L\ne0$, $\alpha\ne0$, and
$m(m-1)w\ne0$. Thus $m_\sigma\ne0$. Using $m$ as the independent
variable gives
\[
 \frac{dv}{dm}=\frac{v_\sigma}{m_\sigma},
 \qquad
 \frac{dw}{dm}=\frac{w_\sigma}{m_\sigma}.
\]
Cancelling the common factor $\Lambda$ gives the two ODEs
\eqref{g:rootv} and \eqref{g:rootomega}.

For the converse, let $v=v(m)$ and $w=w(m)$ solve
\eqref{g:rootv} and \eqref{g:rootomega}. Define $\alpha(m)$,
$\beta(m)$, and $\sigma(m)$ by \eqref{g:inverseroots}--\eqref{g:inverse}
on a region where the denominator and the Jacobian determinant
of the inverse change are nonzero and $(\alpha-\sigma)L\ne0$.

Together, \eqref{g:inverseroots} and \eqref{g:inverse} express
$\alpha$, $\beta$, and $\sigma$ as rational functions of $m,v,w$.
For any one of these functions $G=G(m,v,w)$, the chain rule gives
\[
 \frac{\dd G}{\dd m}
 =\frac{\partial G}{\partial m}
 +\frac{\partial G}{\partial v}v'
 +\frac{\partial G}{\partial w}w'.
\]
We take the partial derivatives before substituting $v=v(m)$
and $w=w(m)$, and use \eqref{g:rootv} and \eqref{g:rootomega}
for $v'$ and $w'$.

Applying this rule to the inverse change of variables gives
\[
 \begin{aligned}
 2(\alpha-\sigma)L\,\alpha'&=\alpha(K-L)\sigma',\\
 2(\alpha-\sigma)L\,\beta'&=-\beta(3L+2K)\sigma'.
 \end{aligned}
\]

It also gives
\begin{equation}
 \sigma'=\frac{(\sigma-\alpha)L}{2m(m-1)\alpha^2w}\ne0.
 \label{g:param}
\end{equation}
Thus $\sigma=\sigma(m)$ is locally invertible, and we can use
$\sigma$ as the independent variable. Substituting
$\alpha'=\alpha_\sigma\sigma'$ and $\beta'=\beta_\sigma\sigma'$
into the identities above and dividing by $\sigma'$ recovers
\eqref{g:system}.

For a fixed labeling of the roots, the nonzero Jacobian determinant
in \eqref{g:jac} gives a local inverse. This establishes a local
one-to-one correspondence between the solutions of the two systems.
\end{proof}

\subsection{Linearization by an Abelian integral}

The classical Fuchs--Painlev\'e elliptic formulation uses the
Picard--Fuchs operator on an incomplete elliptic integral with
a moving endpoint~\cite{Takasaki2001}. Here the differential
has poles of the second kind, and its Picard--Fuchs identity
produces a homogeneous linear equation along solutions of the
scaling system.

We consider the generic case $\beta\ne0$. In the domain of
\eqref{g:inverseroots} and \eqref{g:inverse}, this is equivalent to
$v(v-1)(v-m)\ne0$. Solving \eqref{g:rootv} for $w$ gives
\begin{equation}
 w=\frac{m(m-1)v'-v(v-1)}{2v(v-1)(v-m)},
 \label{g:omegaslope}
\end{equation}
Substituting this expression into \eqref{g:rootomega} gives
the nonlinear second-order ODE
\begin{equation}
 \begin{aligned}
 v''={}&\frac32\left(\frac1v+\frac1{v-1}+\frac1{v-m}\right)(v')^2\\
 &-3\left(\frac1m+\frac1{m-1}+\frac1{v-m}\right)v'
 +\frac{3v(v-1)}{2m(m-1)(v-m)}.
 \end{aligned}\label{g:secondorder}
\end{equation}

To find a linearizing substitution $h=\Phi(m,v(m))$, consider
the coefficient of $(v')^2$ in $h''$ after substituting
\eqref{g:secondorder}. Its vanishing requires
\[
 \frac{\Phi_{vv}}{\Phi_v}
 =-\frac32\left(\frac1v+\frac1{v-1}+\frac1{v-m}\right).
\]
Integration at fixed $m$ gives
$\Phi_v=C(m)[v(v-1)(v-m)]^{-3/2}$ on a local branch.
We take $C(m)=1$ and fix the primitive by integration from infinity.

\begin{theorem}\label{g:linearization}
Let $(v_0,w_0,m_0)$ satisfy the assumptions of
Proposition~\ref{g:rootprop} and $v_0(v_0-1)(v_0-m_0)\ne0$.
In the complex $x$-plane, choose a path from infinity to $v_0$
that avoids $0,1,m_0$, and choose a branch of
$\sqrt{x(x-1)(x-m_0)}$ along it. By analytic continuation for
$(m,v)$ near $(m_0,v_0)$, we define the Abelian integral of the
second kind on the curve $y^2=x(x-1)(x-m)$ by
\begin{equation}
 \Phi(m,v)=\int_{\infty}^{v}
 \frac{dx}{[x(x-1)(x-m)]^{3/2}}.
 \label{g:Abelian}
\end{equation}
We use a fixed local labeling of the roots and transport the
chosen sheet and relative integration path as $m$ and $v$ vary.
The path avoids the finite poles and branch points throughout
this local continuation. The substitution
$h(m)=\Phi(m,v(m))$ takes \eqref{g:secondorder} to the linear
hypergeometric equation
\begin{equation}
 4m(1-m)h''+12(1-2m)h'-21h=0.
 \label{g:Gauss}
\end{equation}
Together with the inverse change \eqref{g:inverseroots}--\eqref{g:inverse}
and formula \eqref{g:omegaslope}, this establishes a local equivalence
between the full system \eqref{g:system} and \eqref{g:Gauss}.
\end{theorem}
\begin{proof}
Set $M=m(1-m)$ and $g(m,x)=[x(x-1)(x-m)]^{-3/2}$. The following
identity holds.
\begin{equation}
 (4M\partial_m^2+12M'\partial_m-21)g
 =\partial_x\!\left(\frac{6x(x-1)}{x-m}g\right),
 \label{g:certificate}
\end{equation}
It follows from the two logarithmic derivatives of $g(m,x)$.
\[
 \frac{g_m}{g}=\frac{3}{2(x-m)},\qquad
 \frac{g_x}{g}=-\frac32\left(\frac1x+\frac1{x-1}+\frac1{x-m}\right).
\]

Let $v=v(m)$ be any twice differentiable function in the domain
under consideration and set $h(m)=\Phi(m,v(m))$. At this stage
$v$ need not satisfy \eqref{g:secondorder}.

Since $\Phi_v(m,v)=g(m,v)$, the chain rule gives
\[
 h'=\Phi_m+gv',
 \qquad
 h''=\Phi_{mm}+2g_m v'+g_x(v')^2+gv''.
\]
The partial derivatives $\Phi_m,\Phi_{mm}$ are taken at fixed $v$.
The functions $g,g_m,g_x$ are evaluated at $x=v(m)$, and $g_m$ is
the partial derivative with respect to $m$ at fixed $x$. It follows that
\[
 \begin{aligned}
 4Mh''+12M'h'-21h
 ={}&4M\Phi_{mm}+12M'\Phi_m-21\Phi\\
 &+4Mgv''
 +(8Mg_m+12M'g)v'
 +4Mg_x(v')^2.
 \end{aligned}
\]
Integrating \eqref{g:certificate} as in \eqref{g:Abelian} gives
\[
 (4M\partial_m^2+12M'\partial_m-21)\Phi
 =\frac{6v(v-1)}{v-m}g(m,v).
\]

Hence
\[
 \begin{aligned}
 4Mh''+12M'h'-21h
 =4Mg\Bigg[
 &v''+\frac{g_x}{g}(v')^2\\
 &+\left(2\frac{g_m}{g}+3\frac{M'}{M}\right)v'
 +\frac{3v(v-1)}{2M(v-m)}
 \Bigg].
 \end{aligned}
\]

Using
\[
 \frac{g_x}{g}
 =-\frac32\left(\frac1v+\frac1{v-1}+\frac1{v-m}\right),
\]
\[
 2\frac{g_m}{g}+3\frac{M'}{M}
 =3\left(\frac1{v-m}+\frac1m+\frac1{m-1}\right),
\]
\[
 \frac{3v(v-1)}{2M(v-m)}
 =-\frac{3v(v-1)}{2m(m-1)(v-m)}.
\]
we see that the expression in brackets is
$v''-\mathcal R(m,v,v')$, where $\mathcal R$ is the right-hand side
of \eqref{g:secondorder}. Thus
\begin{equation}
 4Mh''+12M'h'-21h
 =4Mg(m,v)\,[v''-\mathcal R(m,v,v')],
\label{g:lineidentity}\end{equation}
The right-hand side vanishes along solutions of \eqref{g:secondorder},
so $h$ satisfies the hypergeometric equation \eqref{g:Gauss}.

For the converse, note that
\[
 \Phi_v(m,v)=g(m,v)\ne0,
\]
Thus we can solve $h=\Phi(m,v)$ locally for $v$. If $h$ satisfies
\eqref{g:Gauss}, the left-hand side of \eqref{g:lineidentity} vanishes
for the recovered function $v$. Since $Mg(m,v)\ne0$, we get
$v''=\mathcal R(m,v,v')$, which is \eqref{g:secondorder}.
\end{proof}

\subsection{The general solution and two first integrals}

The parameters of the hypergeometric equation \eqref{g:Gauss} are
$(3/2,7/2;3)$. For $0<m<1$, we can use
\begin{equation}
 h_1(m)=\HG{\tfrac32}{\tfrac72}{3}{m},\qquad
 h_2(m)=\HG{\tfrac32}{\tfrac72}{3}{1-m}.
 \label{g:basis}
\end{equation}
At $m=1/2$, the two functions have the same positive value and
their derivatives are nonzero and opposite in sign. Thus the
functions are linearly independent. In other regions of $m$, one
can use their analytic continuations or another basis of solutions.

\begin{corollary}\label{g:generalsolution}
In the domain of Theorem~\ref{g:linearization}, the general local
solution of \eqref{g:system} has the parametric representation
\begin{equation}
 \Phi(m,v)=c_1h_1(m)+c_2h_2(m).
 \label{g:implicit}
\end{equation}
After recovering $v$ locally, we compute
\begin{equation}
 v'=\frac{c_1h_1'+c_2h_2'-\Phi_m}{\Phi_v},\qquad
 w=\frac{m(m-1)v'-v(v-1)}{2v(v-1)(v-m)},
 \label{g:reconstruction}
\end{equation}
and then obtain $\alpha,\beta,\sigma$ from \eqref{g:inverseroots}
and \eqref{g:inverse}. Both constants $c_1,c_2$ are essential,
including their common scale.
\end{corollary}
\begin{proof}
From $v(m)$ and $w(m)$, we recover the roots using
\eqref{g:inverseroots}. Formula \eqref{g:inverse} then gives the
parametric solution $m\mapsto(\alpha(m),\beta(m),\sigma(m))$
of \eqref{g:system}.
\end{proof}

Set
\begin{equation}
 \begin{gathered}
 \Psi(m,v,w)=\Phi_m+
 \Phi_v\frac{v(v-1)[1+2(v-m)w]}{m(m-1)},\\
 \mathcal W=h_1h_2'-h_1'h_2.
 \end{gathered}\label{g:Psi}
\end{equation}
In $\Phi_m$, the variable $v$ is held fixed.

\begin{theorem}\label{g:firstintegrals}
Two functionally independent local first integrals of
\eqref{g:system} are
\begin{equation}
 I_1=\frac{\Phi h_2'-\Psi h_2}{\mathcal W},\qquad
 I_2=\frac{\Psi h_1-\Phi h_1'}{\mathcal W}.
 \label{g:integrals}
\end{equation}
They are functions of $(\alpha,\beta,\sigma)$ through the change
of variables \eqref{g:roots} and fixed branches of the integral
\eqref{g:Abelian}.
\end{theorem}
\begin{proof}
Let $v=v(m)$ and $w=w(m)$ be a local solution of
\eqref{g:rootv} and \eqref{g:rootomega} in the domain of
Theorem~\ref{g:linearization}. By this theorem, the function
\[
 h(m)=\Phi(m,v(m))
\]
satisfies \eqref{g:Gauss}. Equation \eqref{g:rootv} and the
definition in \eqref{g:Psi} give
\[
 \begin{aligned}
 h'(m)
 &=\Phi_m(m,v(m))+\Phi_v(m,v(m))v'(m)\\
 &=\Phi_m(m,v(m))
   +\Phi_v(m,v(m))\frac{v(v-1)[1+2(v-m)w]}{m(m-1)}\\
 &=\Psi(m,v(m),w(m)).
 \end{aligned}
\]
We compute $\Phi_m$ at fixed $v$ and evaluate the right-hand side
along the solution of \eqref{g:rootv} and \eqref{g:rootomega}.

The Wronskian $\mathcal W=h_1h_2'-h_1'h_2$ of the solutions
of \eqref{g:Gauss} satisfies
\[
 \mathcal W'=-\frac{3(1-2m)}{m(1-m)}\mathcal W.
\]
Using these identities, direct differentiation of \eqref{g:integrals}
gives $I_1'=I_2'=0$. In addition,
\begin{equation}
 \frac{\partial(I_1,I_2)}{\partial(v,w)}
 =\frac{2}{m(m-1)[v(v-1)(v-m)]^2\mathcal W}\ne0.
 \label{g:intjac}
\end{equation}
Indeed, \eqref{g:Psi} gives
$\Psi_w=2v(v-1)(v-m)\Phi_v/[m(m-1)]$.
The determinant of the linear map $(\Phi,\Psi)\mapsto(I_1,I_2)$
is $1/\mathcal W$, and $\Phi_v^2=[v(v-1)(v-m)]^{-3}$ by
\eqref{g:Abelian}.
\end{proof}

This gives the two local hypergeometric first integrals
conjectured in~\cite[Section~3]{SS}. Adding a locally transported
closed cycle on the elliptic curve to the lifted path changes
$\Phi$ by a period $\Pi(m)$. Integration of \eqref{g:certificate}
over the cycle gives
$4m(1-m)\Pi''+12(1-2m)\Pi'-21\Pi=0$, because the integrated
right-hand side is exact. Thus changing the path in this way
adds the constant coefficients of $\Pi$ in the basis $(h_1,h_2)$
to $(I_1,I_2)$. Reversing the sheet reverses the signs of both
integrals.

For example, take $(\alpha,\beta,\sigma)
=(6/7,-5184/343,-264/49)$ and label the roots
$(24/7,18/7,12/7)$. This gives $(m,v,w)=(1/2,2,1)$
and $v'=-32$ by \eqref{g:rootv}. The path on the real axis
from $+\infty$ to $2$ with the positive square root determines
real values of $\Phi$ and $\Phi_m$. Set
$\Psi=\Phi_m-32\Phi_v$ at $(m,v)=(1/2,2)$ and use
\eqref{g:integrals} at $m=1/2$ to recover the two real
constants of the local solution.

Formula \eqref{g:integrals} expresses the first integrals in terms
of known special functions. In particular, the Abelian integral
$\Phi(m,v)$ can be written in terms of Appell's function as
\begin{equation}
 \Phi(m,v)=-\frac{2}{7v^{7/2}}
 F_1\!\left(\frac72;\frac32,\frac32;\frac92;\frac1v,\frac mv\right).
 \label{g:Appell}
\end{equation}

To derive this formula, first assume $0<m<1$ and $v>1$.
In \eqref{g:Abelian}, choose the positive square root
$\sqrt{x(x-1)(x-m)}$ along the real path from $+\infty$ to $v$.
Set
\[
 x=\frac vt,\qquad dx=-\frac{v}{t^2}\,dt.
\]
Then $x=\infty$ corresponds to $t=0$, and $x=v$ corresponds
to $t=1$. Since
\[
 x(x-1)(x-m)
 =\frac{v^3}{t^3}
 \left(1-\frac tv\right)
 \left(1-\frac{mt}{v}\right),
\]
we obtain
\[
 \Phi(m,v)
 =-v^{-7/2}\int_0^1
 t^{5/2}
 \left(1-\frac tv\right)^{-3/2}
 \left(1-\frac{mt}{v}\right)^{-3/2}\,dt.
\]

We now use Euler's integral representation
\cite[Eq.~16.15.1]{DLMF}.
\[
 \begin{aligned}
 F_1(a_0;b_1,b_2;c_0;X,Y)
 ={}&\frac{\Gamma(c_0)}
          {\Gamma(a_0)\Gamma(c_0-a_0)}
 \\
 &\times\int_0^1
 t^{a_0-1}(1-t)^{c_0-a_0-1}
 (1-Xt)^{-b_1}(1-Yt)^{-b_2}\,dt.
 \end{aligned}
\]
The conditions $\operatorname{Re}c_0>\operatorname{Re}a_0>0$
and $|X|<1$, $|Y|<1$ are sufficient for this representation. Here
\[
 a_0=\frac72,\qquad b_1=b_2=\frac32,\qquad
 c_0=\frac92,\qquad X=\frac1v,\quad Y=\frac mv.
\]
Thus the factor $(1-t)^{c_0-a_0-1}$ equals one, and
\[
 \frac{\Gamma(c_0)}
      {\Gamma(a_0)\Gamma(c_0-a_0)}
 =\frac{\Gamma(9/2)}{\Gamma(7/2)\Gamma(1)}
 =\frac72.
\]
This gives \eqref{g:Appell}.

The double series defining $F_1$ converges for $|X|<1$, $|Y|<1$
\cite[Eq.~16.13.1]{DLMF}. For the arguments in \eqref{g:Appell},
these conditions read
\[
 \left|\frac1v\right|<1,\qquad
 \left|\frac mv\right|<1,
 \qquad\text{that is,}\qquad
 |v|>\max\{1,|m|\}.
\]
In the initial real region $0<m<1$, $v>1$, take $v^{7/2}>0$ on
the right-hand side of \eqref{g:Appell} and define $F_1$ by the
series above. The identity extends to other parameter regions
by analytic continuation of both sides along the same path in
$(m,v)$. This continues the chosen branch of $\Phi$, the factor
$v^{-7/2}$, and the function $F_1$ together.

\section{Invariant surfaces and the Kudashev equation}
\label{sec:surfaces}

\subsection{Solutions on the surfaces \texorpdfstring{$\Delta=0$}{Delta = 0} and \texorpdfstring{$\alpha=0$}{alpha = 0}}

The general solution above was derived under the assumption
$\beta\ne0$. We now examine some of the cases excluded from that
construction, including solutions of \eqref{g:system} on the invariant
surface $\beta=0$. The periodic modulation for the weak-discontinuity
problem in~\cite[Section~6.1]{GarifullinSuleimanov2010} lies on this
surface. In the notation $r_j=t\ell_j(s)$ of that work, this branch
has $\ell_1=0<\ell_2<\ell_3$ in the oscillatory region. The offset,
amplitude, and elliptic modulus of its $\dn^2$ profile are
\[
 C=\ell_2-\ell_3,\qquad A=2\ell_3,\qquad k^2=\ell_2/\ell_3.
\]
The roots of $\mathcal P$ in \eqref{g:ansatz} are $C$,
$C+A(1-k^2)$, and $C+A$. Their sum is $3a=\ell_2+\ell_3=C+A$.
Thus $\mathcal P(3a)=0$, and \eqref{g:cubic} gives
$\beta=P(0)=-24\mathcal P(3a)=0$. In the variable $\rho$ the
roots are $0$, $4\ell_2$, and $4\ell_3$, so $v=0$ and $m=k^2$
where \eqref{g:roots} is defined.

The discriminant $\Delta=\operatorname{disc}_{\rho}P$ of
the polynomial \eqref{g:cubic} is
\[
 \begin{aligned}
 \Delta={}&-27\beta^2
 -4(\alpha+3)(19\alpha^2+60\alpha+36+9\sigma)\beta\\
 &-4[3(\alpha+2)^2+\sigma]^2(2\alpha^2+6\alpha+3+\sigma).
 \end{aligned}
\]
Direct differentiation along solutions of \eqref{g:system} gives
\begin{equation}
 \Delta_\sigma=\frac{1}{\sigma-\alpha}
 \left[3+\frac{2\alpha(5\alpha+6)}{L}\right]\Delta.
 \label{g:Darboux}
\end{equation}
Equations \eqref{g:Darboux} and \eqref{g:system} show that
the surfaces $\alpha=0$, $\beta=0$, and $\Delta=0$ are invariant
in the region $(\alpha-\sigma)L\ne0$.

First consider the surface $\Delta=0$. When $\alpha\ne0$ and $P$
has a double root and a simple root, it is convenient to use the
variables $v,w,m$ from \eqref{g:roots}. Label the roots so that
$\rho_1=\rho_2\ne\rho_3$. Then $m=0$. The case $m=1$ reduces to
this one by exchanging $\rho_1$ and $\rho_3$.
The inverse formulas \eqref{g:inverseroots}--\eqref{g:inverse}
and the right-hand sides of \eqref{g:rootflow} are also defined at
$m=0$, so the identities relating \eqref{g:rootflow} to
\eqref{g:system} still hold. At $m=0$, the solutions with
$v\equiv0$ and $v\equiv1$ give the branches of the intersection
of $\Delta=0$ and $\beta=0$ under \eqref{g:inverseroots}--\eqref{g:inverse}.

If $v(v-1)\ne0$, then $v_\sigma\ne0$ because $w\ne0$ and
$1+2vw\ne0$. The latter follows from $L=P(-\alpha)\ne0$ and
$\rho_1=2\alpha vw$. Taking the ratio $w_\sigma/v_\sigma$ in
\eqref{g:rootflow} at $m=0$ and cancelling the common factor
$1+2vw$ gives the linear equation
\begin{equation}
 \frac{\dd w}{\dd v}
 =\frac{(6v-4)w+5}{4v(v-1)}.
 \label{vpos}
\end{equation}
Integrating \eqref{vpos}, we obtain
\begin{equation}\label{g:doublesolution}
 w(v)=\frac{v\sqrt{v-1}}{2}
 \left[c-\frac{15}{2}\arctan\sqrt{v-1}\right]-\frac54(3v-1),
 \qquad c=\mathrm{const}.
\end{equation}

Using $m=0$ and this function $w(v)$ in
\eqref{g:inverseroots}--\eqref{g:inverse}, we obtain a solution of
\eqref{g:system} in parametric form $(\alpha(v),\beta(v),\sigma(v))$.

If the polynomial \eqref{g:cubic} has a triple root, then
$P(\rho)=[\rho-2(\alpha+3)/3]^3$. Comparing coefficients gives
the curve
\begin{equation}
 \sigma=-\frac{\alpha(5\alpha+12)}{3},\qquad
 \beta=-\frac{8(\alpha+3)^3}{27}.
 \label{g:triple}
\end{equation}
The curve \eqref{g:triple} satisfies system \eqref{g:system}.

On the surface $\alpha=0$, the equation for $\beta$ in
\eqref{g:system} is linear. Integrating it gives
\begin{equation}
 \alpha=0,\qquad \beta=-2\sigma-8+c\sigma^{3/2}, \label{g:half}
\end{equation}
where $c$ is constant. For real solutions on each of the intervals
$\sigma<0$ and $\sigma>0$, one can use $|\sigma|^{3/2}$ with a
real constant $c$. At $\alpha=0$, we have $L=\beta$, so
$(\alpha-\sigma)L$ vanishes at the intersection of $\alpha=0$
and $\beta=0$. The formulas above apply where
$(\alpha-\sigma)L\ne0$ and the right-hand sides of \eqref{g:system}
are defined.

\subsection{Scalar reduction on the surface \texorpdfstring{$\beta=0$}{beta = 0}}

On this surface, $\beta_\sigma=0$ and
\begin{equation}
 L\big|_{\beta=0}=-\alpha[6(\alpha+1)(\alpha+2)+\sigma].
 \label{g:Wzero}
\end{equation}
Substituting \eqref{g:Wzero} into the first equation of
\eqref{g:system} gives, wherever $(\alpha-\sigma)L\ne0$,
\begin{equation}
 \alpha_\sigma=\frac{1}{2(\sigma-\alpha)}
 \left[\alpha+\frac{K}{6(\alpha+1)(\alpha+2)+\sigma}\right].
 \label{g:reduced}
\end{equation}
In this region, every solution $\alpha=\alpha(\sigma)$ of
\eqref{g:reduced}, together with $\beta(\sigma)\equiv0$, solves
\eqref{g:system}. For $\alpha\ne-3$, introduce the variable
\begin{equation}
 r=\frac{3(\alpha+2)^2+\sigma}{(\alpha+3)^2}.
 \label{g:r}
\end{equation}
Along solutions of \eqref{g:reduced}, we have
\begin{equation}
 r_\sigma=\frac{2(\alpha+3)r(r-1)}
 {(\sigma-\alpha)[6(\alpha+1)(\alpha+2)+\sigma]}.
 \label{g:rsigma}
\end{equation}
Where $r_\sigma\ne0$, we can use $r$ as the independent variable.
This gives the Riccati equation
\begin{equation}
 \alpha_r=\frac{r(\alpha+1)(\alpha+3)+\alpha(3\alpha+4)}{4r(r-1)}.
 \label{g:rRiccati}
\end{equation}

\begin{proposition}\label{g:reducedsolution}
Let $Y$ be a nontrivial solution of the linear ODE
\begin{equation}
 r(1-r)Y_{rr}+(2-r)Y_r+\frac1{16}Y=0.
 \label{g:reducedGauss}
\end{equation}
Then the formula
\begin{equation}
 \alpha(r)=\frac{12rY_r}{Y-8rY_r}
 \label{g:aparam}
\end{equation}
together with \eqref{g:r}, parametrizes the general local solution
of \eqref{g:system} on $\beta=0$ near any point where
\[
 r(r-1)(\alpha+3)(Y-8rY_r)\ne0,\qquad
 (\alpha-\sigma)L\ne0,\qquad \sigma_r\ne0.
\]
\end{proposition}

\begin{proof}
Where $Y\ne0$, set $p=Y_r/Y$. Equation \eqref{g:reducedGauss} gives
\[
 p_r=-p^2-\frac{(2-r)p+1/16}{r(1-r)}.
\]
The substitution $\alpha=12rp/(1-8rp)$ gives \eqref{g:rRiccati}.
At a point where $Y=0$ and $Y-8rY_r\ne0$, formula \eqref{g:aparam}
defines an analytic function $\alpha(r)$ in a neighborhood of
that point. Since $Y_r\ne0$, the zero of $Y$ is isolated, and
\eqref{g:rRiccati} holds there by continuity.

For any admissible initial value $\alpha_0$ at $r_0\ne0,1$,
choose the solution of \eqref{g:reducedGauss} with initial data
\[
 Y(r_0)=4r_0(2\alpha_0+3),\qquad Y_r(r_0)=\alpha_0.
\]
Then $Y(r_0)-8r_0Y_r(r_0)=12r_0\ne0$, and \eqref{g:aparam}
gives $\alpha(r_0)=\alpha_0$. By uniqueness of the initial value
problem, this gives every local solution of \eqref{g:rRiccati}
with admissible initial data. When $\sigma_r\ne0$, the relation
$\sigma=\sigma(r)$ from \eqref{g:r} is locally invertible and gives
a solution $\alpha=\alpha(\sigma)$ of \eqref{g:reduced}.
\end{proof}

In particular, for $0<r<1$, the solution of \eqref{g:reducedGauss}
has the form
\begin{equation}
 \begin{aligned}
 Y_1&=\HG{-\tfrac14}{\tfrac14}{2}{r},\\
 Y_2&=(1-r)^2\HG{\tfrac94}{\tfrac74}{3}{1-r},\qquad
 Y=C_1Y_1+C_2Y_2.
 \end{aligned}\label{g:reducedbasis}
\end{equation}

If $r$ is constant, \eqref{g:rsigma} gives $r=0$ or $r=1$ in
the region under consideration. By \eqref{g:r}, these values
correspond to the curves
\[
 \sigma=-3(\alpha+2)^2,\qquad
 \sigma=(\alpha+3)^2-3(\alpha+2)^2.
\]
Both curves satisfy \eqref{g:reduced} wherever
$(\alpha-\sigma)L\ne0$.

\begin{remark}
When $P$ has distinct roots, we can integrate the reduction on
$\beta=0$ directly in $(v,w,m)$. Label the roots so that $\rho_1=0$.
Then \eqref{g:roots} gives $v=0$, and \eqref{g:rootomega} becomes
\[
 m(m-1)w'=mw^2-(2m+1)w+\frac54.
\]
The substitution $w=\tfrac12+(1-m)G'/G$ reduces this equation to
the linear hypergeometric equation
\[
 m(1-m)G''-(2m+1)G'+\frac34G=0,
\]
where primes denote derivatives with respect to $m$. We recover
the solution of \eqref{g:system} from
\eqref{g:inverseroots}--\eqref{g:inverse} with $v=0$. Wherever $r$
in \eqref{g:r} is defined, we have $r=4m/(1+m)^2$.
\end{remark}

\subsection{Connection with the Kudashev equation}

\begin{theorem}\label{g:Kmap}
On the surface $\beta=0$, let $r$ be given by \eqref{g:r}. Set
\[
 q=\frac{(3r+17)(\alpha+3)-30}{7(2\alpha+3)},\qquad
 Q=q^2+5(3r+1).
\]
In the region where
\[
 (\alpha-\sigma)L\ne0,\qquad
 (\alpha+3)r(r-1)(2\alpha+3)Q\ne0,
\]
choose a local branch of $\sqrt{3Q}$. The change of variables
\begin{equation}\label{g:Kmapformula}
 R=\frac{q}{\sqrt{3Q}},\qquad
 z=4R-14R^3+\frac{50(1-9r)}{(\sqrt{3Q})^3}
\end{equation}
is locally invertible. Where $(54R^3-9R+z)(2R+3z)\ne0$, it gives
a local one-to-one correspondence between solutions of
\eqref{g:reduced} and solutions of the Kudashev equation
\eqref{eq:K} with initial data in the local image.
\end{theorem}

\begin{proof}
Equation \eqref{g:rsigma} gives $r_\sigma\ne0$. Differentiating $q$
and using \eqref{g:rRiccati}, we obtain
\[
 q_r=\frac{7q^2+2(3r-1)q-5(3r+1)}{12r(r-1)}.
\]
Using this identity to differentiate \eqref{g:Kmapformula} along
a solution, we find
\[
 \begin{aligned}
 \frac{\dd R}{\dd r}
 &=-\frac{\sqrt{3Q}}{180r(r-1)}
     (486R^4-171R^2+9zR+5),\\
 \frac{\dd z}{\dd r}
 &=-\frac{\sqrt{3Q}}{20r(r-1)}
     (54R^3-9R+z)(2R+3z).
 \end{aligned}
\]
Thus $\dd z/\dd r\ne0$, and the ratio of these derivatives gives
the right-hand side of \eqref{eq:K}.

The partial derivatives
\[
 \frac{\partial r}{\partial\sigma}=\frac{1}{(\alpha+3)^2},
 \qquad
 \left.\frac{\partial q}{\partial\alpha}\right|_r
 =\frac{9(1-r)}{7(2\alpha+3)^2}
\]
and the Jacobian determinant of \eqref{g:Kmapformula}
\[
 \frac{\partial(R,z)}{\partial(r,q)}=-\frac{375(r-1)}{Q^3}
\]
are nonzero, so the map $(\alpha,\sigma)\mapsto(R,z)$ is locally
invertible. The converse follows from uniqueness for the initial
value problem for \eqref{eq:K}. Given initial data for \eqref{eq:K} in this image,
take their local preimage as initial data for \eqref{g:reduced}.
The image of the resulting solution has the prescribed initial data.
\end{proof}

Changing the sign of $\sqrt{3Q}$ corresponds to the symmetry
$(R,z)\mapsto(-R,-z)$ of the Kudashev equation. The full two-component
system has one more essential constant.

\begin{remark}
For $v=0$, formulas \eqref{g:inverseroots}--\eqref{g:inverse} give
$\beta=0$, $\alpha=-3/[1+(m+1)w]$, and $r=4m/(m+1)^2$.
Substituting these expressions into \eqref{g:Kmapformula} gives
the variables $R,z$ of the Kudashev equation in terms of $w,m$:
\[
 \begin{aligned}
 q&=\frac{(7m^2+26m+7)w-10(m+1)}
          {7(m+1)[(m+1)w-1]},\qquad
 Q=q^2+\frac{5(m^2+14m+1)}{(m+1)^2},\\[3pt]
 R&=\frac{q}{\sqrt{3Q}},\qquad
 z=4R-14R^3+\frac{50(m^2-34m+1)}
                   {(m+1)^2\bigl(\sqrt{3Q}\bigr)^3}.
 \end{aligned}
\]
\end{remark}

On the real periodic scaling branch above, $\rho_1=0$ and the
roots in \eqref{g:roots} can be ordered increasingly. Then $m=k^2$,
$0<m<1$, and $r=4m/(1+m)^2$. On the positive square-root
branch of \eqref{g:Kmapformula}, shift and rescale the Kudashev
profile variable by $\xi=\sqrt{3Q}(v_0+R)/5$. The cubic in
\eqref{eq:Kcubic}, after multiplication by a nonzero constant,
becomes
\[
 \xi^3-3(3r+1)\xi-2(1-9r)
  =(\xi-2)(\xi+1-3\sqrt r)(\xi+1+3\sqrt r).
\]
Its three roots are $-1-3\sqrt r$, $-1+3\sqrt r$, and $2$, in
increasing order. The Kudashev profile modulus $k_{\rm K}$ in
\eqref{eq:Kperiodprofile} therefore satisfies
\[
 k_{\rm K}^2=\frac{1-\sqrt r}{1+\sqrt r},\qquad
 k_{\rm K}=\frac{1-\sqrt m}{1+\sqrt m}.
\]
This is the descending Landen relation between the moduli. It
specifies the real elliptic shapes on the regular part of the
correspondence. Identifying the image of the scaling branch with
Potemin's solution would additionally require checking the
Kudashev phase normalization and matching at the oscillation edges.

\section{Conclusion}\label{sec:conclusion}

We reduced the two-component system \eqref{g:system}, which arises
from a scaling symmetry of the KdV equation, to the linear
hypergeometric equation \eqref{g:Gauss} locally. The reduction uses
a change of variables based on the roots of a cubic polynomial and
the Abelian integral \eqref{g:Abelian}. We obtained the general local
solution with two essential constants and the two functionally
independent first integrals \eqref{g:integrals}.

We studied the invariant surfaces $\alpha=0$, $\beta=0$, and
$\Delta=0$. On $\beta=0$, the system reduces to the scalar equation
\eqref{g:reduced}, which can also be integrated using a hypergeometric
equation. An explicit algebraic change of variables gives a local
equivalence between this reduction and the Kudashev equation
\eqref{eq:K}. On the regular part of the real periodic scaling branch, the
map relates the two profile moduli by a descending Landen
transformation. The correspondence is local; phase normalization
and matching at the edges are additional conditions for identifying
a physically selected Kudashev solution.

The two methods in~\cite{OF,DN} integrate the Kudashev equation
by reducing differential equations with $\mathrm{SL}(2,\mathbb R)$
symmetry and by constructing non-polynomial invariants, respectively.
Developing a general integration theory that includes system
\eqref{g:system} is a topic for future work.

\end{document}